\documentclass[11pt]{article}
\usepackage[T1]{fontenc}
\usepackage{lmodern}
\usepackage[margin=1in,top=.94in,bottom=.96in]{geometry}
\usepackage{microtype}
\usepackage{amsmath,amssymb,amsthm,mathtools}
\usepackage[dvipsnames]{xcolor}
\usepackage[
  colorlinks=true,
  linkcolor=ForestGreen!45!black,
  citecolor=ForestGreen!45!black,
  urlcolor=ForestGreen!50!black
]{hyperref}
\hypersetup{pdftitle={Near-Optimal Affine Extractors over Polynomial-Sized Fields},,
            pdfauthor={Eshan Chattopadhyay}}
\usepackage[nameinlink,noabbrev]{cleveref}
 \newtheorem{thm}{Theorem}
\newtheorem{theorem}{Theorem}[section]
\newtheorem{lemma}[theorem]{Lemma}
\newtheorem{claim}[theorem]{Claim}
\newtheorem{remark}[theorem]{Remark}
\crefname{remark}{Remark}{Remarks}
\theoremstyle{definition}
\newtheorem{definition}[theorem]{Definition}
\crefname{thm}{Theorem}{Theorems}
\crefname{theorem}{Theorem}{Theorems}
\crefname{lemma}{Lemma}{Lemmas}
\crefname{claim}{Claim}{Claims}
\crefname{definition}{Definition}{Definitions}
\crefname{section}{Section}{Sections}
\crefname{subsection}{Section}{Sections}
\crefname{equation}{Equation}{Equations}

\newcommand{\eps}{\varepsilon}
\newcommand{\F}{\mathbb{F}}
\newcommand{\Fq}{\F_q}
\newcommand{\Fp}{\F_p}
\newcommand{\E}{\mathbb{E}}
 \newcommand{\Ext}{\mathsf{Ext}}
\newcommand{\TV}{\Delta}
\newcommand{\minH}{H_\infty}
\newcommand{\cX}{\mathcal{X}}
\newcommand{\U}{\mathbf{U}}
\newcommand{\poly}{\operatorname{poly}}
\newcommand{\X}{\mathbf{X}}
\newcommand{\Y}{\mathbf{Y}}
\newcommand{\ZZ}{\mathbf{Z}}
\newcommand{\abs}[1]{\left\lvert#1\right\rvert}
\newcommand{\eqchar}[1]{\mathrm{e}_q\!\left(#1\right)}
\newcommand{\ip}[2]{\langle #1,#2\rangle}
\newcommand{\NP}{\mathcal{N}}
\title{\Large\bfseries Near-Optimal Affine Extractors over Polynomial-Sized Fields}
\author{
  Eshan Chattopadhyay\thanks{Supported by NSF Award CCF-2514586.}\\[4pt]
  \normalsize Cornell University, USA\\
  \normalsize\href{mailto:eshan@cs.cornell.edu}{\texttt{eshan@cs.cornell.edu}}
}
\date{}

\begin{document}
\maketitle

\begin{abstract}
\normalsize
An affine source of dimension \(k\) is uniform over a
\(k\)-dimensional affine subspace of \(\Fq^n\). We present an explicit extractor for affine sources of
dimension \(k\) that outputs \((1-\delta)k\) field elements with
error \(q^{-\Omega(k)}\), for any $\delta>0$. Our construction works over any
finite field of size \(q\ge n^C\), where \(C\) depends only on \(\delta\), with no restriction on the characteristic.
Thus, we obtain negligible error for every \(k=\omega(1)\)
over polynomial-sized fields. For \(k=n^{o(1)}\), all previously known
explicit constructions achieving negligible error required \(q\) to be
superpolynomial in \(n\).

Our  extractor construction is quite simple, and the key ingredient in
its analysis is an exponential sum estimate of Adolphson and Sperber
(\emph{Bull. Amer. Math. Soc.}, 1987) and its generalization by Denef and
Loeser (\emph{Invent. Math.}, 1991).
\end{abstract}

\section{Introduction}\label{sec:intro}

Randomness is a crucial resource in computation, security and more. However,  high-quality randomness required by many applications
is often difficult to obtain in practice, as natural sources may be biased or arbitrarily correlated. The
primary goal of the area of randomness extraction is to bridge this gap by
converting defective sources of randomness into nearly uniform bits.

 The quality of a source of randomness \(\X\) is measured using its
 min-entropy, defined as
\(\minH(\X)=\min_{x\in\operatorname{supp}(\X)}
\log_2\big(1/\Pr[\X=x]\big)\). An \((n,k)\)-source is a
distribution on \(\{0,1\}^n\) with min-entropy at least \(k\). 
 To formally define extractors, we recall the definition of statistical distance: for two random variables \(\X,\Y\) over a finite set \(\Omega\),
define their statistical distance as
\(\TV(\X,\Y)=\frac12\sum_{x\in\Omega}|\Pr[\X=x]-\Pr[\Y=x]|\).
Let \(\U_\Gamma\) denote the uniform distribution over a finite
set \(\Gamma\).

\begin{definition}
For finite sets \(\Omega,\Gamma\) and a class \(\cX\) of distributions
on \(\Omega\), a function \(\Ext:\Omega\to\Gamma\) is a
 \((k,\eps)\)-extractor for \(\cX\) if \(\TV(\Ext(\X),\U_\Gamma)\le\eps\) for every
\(\X\in\cX\) with \(\minH(\X)\ge k\).
\end{definition}

It is folklore that there cannot exist a non-trivial extractor for the class of
\((n,n-1)\)-sources. One way around this is to assume that the
extractor has access to a short independent uniform seed. In this paper,
we focus on deterministic extraction, where no such seed is
available and thus one must assume additional structure on the
source. 

This has led to a rich body of work on extractors for various classes
of structured sources, including independent sources~\cite{Vaz,CG},
efficiently samplable sources~\cite{TV}, small-space sources~\cite{KRVZ},
sources sampled by constant-depth circuits~\cite{Vio}, sources
with algebraic structures~\cite{GR,DGW,Dvi}, and more. 

\subsection{Affine extractors}\label{sec:affine}

Our focus will be to design extractors for affine sources over large finite fields.
We use \(k\) to denote the dimension over \(\Fq\) and measure the
output length in field elements.

\begin{definition}[Affine sources and affine extractors]\label{def:affine}
An \((n,k)_q\)-affine source is a random variable that is uniform
over an affine subspace of \(\Fq^n\) of dimension at least \(k\).
A \((k,\eps)\)-affine extractor is a \((k\log q,\eps)\)-extractor
for the class of affine sources over \(\Fq^n\).
\end{definition}

In this paper, we focus on the setting where the field size $q$ is
$\poly(n)$. Our goal will be to construct affine extractors with
near-optimal parameters, namely output length $m$ close to $k$ and
error $q^{-\Omega(k)}$. For \(k=\omega(1)\), such an error bound is negligible, i.e.,
\(n^{-\omega(1)}\), as is often required in cryptographic applications.
For example, suppose an adversary learns the values of \(n-k\) fixed
linear functions of a uniformly random secret in \(\Fq^n\). Conditioned on this leakage, the secret is an
\((n,k)_q\)-affine source. Even the special case in which the adversary learns \(n-k\) fixed
coordinates leads to the well-studied class of weak sources called
oblivious symbol-fixing sources~\cite{CGHFRS85,KZ07}, for which
extractors have applications to exposure-resilient functions and
all-or-nothing transforms~\cite{CDHKS00,KZ07}.

\paragraph{Prior work.}
Gabizon and Raz~\cite{GR} constructed an explicit affine extractor
over polynomial-sized fields with  error bound  inverse polynomial in \(q\).  
Bourgain, Dvir and Leeman~\cite{BDL} obtained error
\(q^{-\Omega(k)}\) for a class of large prime fields.\footnote{They
require \(q>n^{C\log\log n}\) to be a prime such that \(q-1\)
has \(O(\log\log q)\) distinct prime factors.} Guo, Volk, Jalan and
Zuckerman~\cite{GVJZ} extended this result to all prime fields
of size \(q\ge n^{C\log\log n}\).  

Affine extractors have also been extensively studied over small
fields~\cite{BSHRVW01,Bou,DG10,Yeh11,Li11,BK12}, particularly over
\(\F_2\)~\cite{CL16,Li16,CGL21,CL22,Li23,LZ24,DG26,LZ26}.
In this setting, no explicit affine extractor with negligible error
is known for \(k=n^{o(1)}\).

\paragraph{Our result.}
We give a simple construction of an affine extractor over
polynomial-sized fields with near optimal parameters.

\begin{thm}[Informal version of \cref{thm:main}]\label{thm:informal}
There is an absolute constant \(C\) such that for every \(k\) and
every finite field \(\Fq\) of size \(q\ge n^C\), there is an explicit
extractor \(\Ext:\Fq^n\to\Fq^m\) for \((n,k)_q\)-affine sources
with output length \(m=0.9k\) and error \(q^{-\Omega(k)}\).
\end{thm}

More generally, we can take \(m=(1-\delta)k\) for any constant
\(0<\delta<1\), with the constants in the field size and error
depending only on \(\delta\). Our construction works in every positive characteristic.

\begin{remark}
For \(m=(1-\delta)k\) and the field sizes we consider, the standard
probabilistic argument  shows that a uniformly random function \(\Fq^n\to\Fq^m\) achieves
error \(O(q^{-\delta k/2})\) with high probability. Our construction
matches this up to a constant in the exponent.  

For \(k<n\), a standard second-moment argument shows that every
affine extractor with a nontrivial output alphabet has error at least
\(\Omega(q^{-k/2})\) (see, e.g., Li and Zhong~\cite{LZ26}
for the Boolean case over \(\F_2\)).
Thus, over polynomial-sized fields, \(k=\omega(1)\) is necessary
for negligible error.
\end{remark}

We give an overview of the proof of \cref{thm:informal} in
\cref{sec:overview}, present the necessary preliminaries in \cref{sec:prelim},
and prove the main theorem in \cref{sec:main}.

\paragraph{AI methodology} The key ideas for the analysis of the extractor construction are due to ChatGPT Astra. The extractor construction and  initial proof approaches are due to the author. AI was also used to help prepare the paper, including turning proof sketches into proofs, carrying out routine calculations, checking correctness, and copyediting.

\section{Proof overview}\label{sec:overview}

Here we outline the main ideas that go into the proof of \cref{thm:informal} for the case of a prime field
\(\Fq\) of size \(q\ge n^C\), for a sufficiently large
constant \(C\).
We aim to extract \(m=0.9k\) field elements with error
\(q^{-\Omega(k)}\) from any affine source of dimension \(k\).

The construction is simple: for \(j=1,\ldots,m\), let
\[
    \Ext(x)_j=x_1^{n+j-1}+x_2^{n+j-2}+\cdots+x_n^j.
\]

Fix a \(k\)-dimensional affine subspace \(V\) of \(\Fq^n\) and let
\(\X\) be uniform over \(V\). For \(\lambda\in\Fq^m\), write
\(P_\lambda(x)=\ip{\lambda}{\Ext(x)}=\sum_{j=1}^m\lambda_j\Ext(x)_j\),
where \(\ip{u}{v}\) denotes the standard inner product over \(\Fq\).
We measure the bias of \(P_\lambda(\X)\) by
\(\abs{\E[\eqchar{P_\lambda(\X)}]}\), where
\(\eqchar{z}=\exp(2\pi\mathrm{i}z/q)\).  

By Vazirani's XOR lemma (\cref{lem:xor}), it suffices to show that
\begin{equation}\tag{*}\label{eq:overview-bias}
   \abs{\E_{x\in V}[\eqchar{P_\lambda(x)}]}\le (2n/\sqrt q)^k
   \qquad\text{for every nonzero }\lambda\in\Fq^m.
\end{equation}

Fix a nonzero \(\lambda\in\Fq^m\). Since each monomial of
\(P_\lambda\) involves a single variable, we can group the terms
according to the variable they involve. For each \(i\in[n]\),
let \(P_i(x_i)\) denote the sum of the terms involving \(x_i\).
Thus, \(P_\lambda(x)=\sum_{i=1}^n P_i(x_i)\), where
\(P_i(z)=\sum_{j=1}^m\lambda_j z^{n-i+j}\). Let $D_i$ denote the degree of $P_i$.

 The following easy claim establishes properties of the polynomials
\(P_i\) that will be useful in bounding the bias of \(P_\lambda\)
on \(V\).
\begin{claim}[Informal version of \cref{cl:degrees}]
\label{cl:overview-degrees}
Let \(s\) be the largest index with \(\lambda_s\ne0\).
For every \(i\in[n]\), the leading term of \(P_i(z)\) is
\(\lambda_s z^{n-i+s}\). In particular, the degrees
\(D_i=n-i+s\) satisfy \(2n>D_1>D_2>\cdots>D_n\ge1\).
\end{claim}

Towards proving~\eqref{eq:overview-bias}, we first consider the
simpler case where the affine subspace \(V\) is of the form
\[
   V=\{x\in\Fq^n : x_i=c_i \text{ for all } i\notin I\},
\]
for some \(I\subseteq[n]\) of size \(k\) and constants
\(c_i\in\Fq\). Thus, for \(x\) sampled uniformly from \(V\), the
coordinates \((x_i)_{i\in I}\) are independent and uniform over
\(\Fq\).

This special case illustrates why shifting the exponents across
outputs is useful. In the earlier constructions of~\cite{BDL,GVJZ},
each output is a linear combination of the same set of powers.
More precisely, for a suitable matrix \(A=(a_{ji})\in\Fq^{m\times n}\)
and exponents \(d_1,\ldots,d_n\), the extractor in these works
is defined as
\[
   \Ext(x)_j=\sum_{i=1}^n a_{ji}x_i^{d_i}.
\]
It follows that \(P_i(z)=\big(\sum_{j=1}^m\lambda_j a_{ji}\big)z^{d_i}\).
Thus, by choosing a nonzero \(\lambda\) orthogonal to any \(m-1\)
columns of \(A\) indexed by \(I\), we ensure that at most
\(k-m+1\) of the polynomials \(P_i\) with \(i\in I\) are
nonconstant. Even a bias bound of
\(q^{-(k-m+1)/2}\) would be insufficient to offset the factor
of \(q^{m/2}\) in the XOR lemma for \(m=0.9k\).

In our construction, \(P_i(z)=\sum_{j=1}^m\lambda_j z^{n-i+j}\),
and the distinct exponents ensure that \(P_i\) is nonconstant
for every \(i\in I\) and every nonzero \(\lambda\). Since \(q\)
is prime and \(1\le D_i<2n<q\), Weil's bound~\cite{Weil48} (the one-variable
case of \cref{lem:weighted}) gives a bias of at most
\((D_i-1)/\sqrt q\le 2n/\sqrt q\) for each \(P_i\).
By independence, we thus obtain the desired bias bound of
\((2n/\sqrt q)^k\) in~\eqref{eq:overview-bias}, completing
the proof in this special case.

We now turn to the case of an arbitrary \(k\)-dimensional affine
subspace \(V\). We can still identify \(k\) independent and uniform
coordinates, but the remaining coordinates need no longer be
constant. Following Bourgain, Dvir and Leeman~\cite{BDL}, we scan
the coordinates from left to right and call a coordinate \(x_i\)
 free if its value on \(V\) is not determined by the
preceding coordinates.

\begin{claim}[Informal version of \cref{cl:pivots}]\label{cl:overview-pivots}
There are exactly \(k\) free coordinates \(y_j=x_{i_j}\), with
\(i_1<\cdots<i_k\), which are independent and uniform over \(\Fq\).
Each remaining coordinate \(x_i\) is an affine function of the
\(y_j\)'s with \(i_j<i\).
\end{claim}

Let \(I=\{i_1,\ldots,i_k\}\) and write \(x_i=L_i(y)\) for each
\(i\notin I\). The restriction of \(P_\lambda\) to \(V\) is thus
given by
\[
    P(y)=\sum_{j=1}^k P_{i_j}(y_j)
         +\sum_{i\notin I}P_i(L_i(y)).
\]
The difficulty is that a single term in the second sum can
involve several free variables, and hence the average
in~\eqref{eq:overview-bias} need no longer factor. We thus
need a multivariate analogue of Weil's bound.

A natural approach, taken in~\cite{BDL,GVJZ}, is to use an
exponential sum estimate of Deligne~\cite[Theorem~8.4]{Del74}.
A particularly useful
special case of this estimate states that if a polynomial
\(F\in\Fq[y_1,\ldots,y_k]\) is of the form
\[
    F(y)=c_1y_1^D+\cdots+c_ky_k^D+G(y),
\]
where the \(c_j\)'s are nonzero, \(D<q\) and \(G\) has total
degree strictly less than \(D\), then
\[
    \abs{\E_{y\in\Fq^k}[\eqchar{F(y)}]}
    \le \left(\frac{D-1}{\sqrt q}\right)^k.
\]
In particular, if \(D\le 2n+1\), this gives the bound in~\eqref{eq:overview-bias}.

Recall from \cref{cl:overview-degrees} that the leading term
of \(P_{i_j}(y_j)\) is \(\lambda_s y_j^{a_j}\), where
\(a_j=D_{i_j}\). Unfortunately, the exponents
\(a_1,\ldots,a_k\) are all distinct, and hence we cannot
directly apply the above estimate.

To overcome this difficulty, the authors of~\cite{BDL,GVJZ}
use a change of variables to bring the leading powers to a
common degree. In our notation, the idea is to take a common
multiple \(D\) of \(a_1,\ldots,a_k\) and make the substitution
\(y_j=z_j^{D/a_j}\), so that \(y_j^{a_j}=z_j^D\).
Their choice of exponents ensures that these substitutions
are permutations of \(\Fq\), and hence preserve the bias.

The drawback of this approach is that the resulting bound
incurs a factor of \((D-1)/\sqrt q\) per variable. In both constructions~\cite{BDL,GVJZ}, the \(n\) exponents
are chosen so that their least common multiple \(L\) satisfies
\(L\le q^\eta\) for a sufficiently small constant \(\eta>0\).\footnote{In~\cite{BDL}, \(D\) is the least common multiple
of the exponents corresponding to the \(k\) free coordinates
(and hence \(D\mid L\)), while in~\cite{GVJZ}, \(D=L\).}
Since \(L\) has at least \(n\) distinct positive divisors, the
standard divisor bound gives \(n\le L^{o(1)}\). Thus \(L\),
and consequently \(q\), must be superpolynomial in \(n\).

To motivate our approach, observe that under the above change
of variables, a monomial \(y_1^{\alpha_1}\cdots y_k^{\alpha_k}\)
becomes a monomial of total degree
\[
    D\left(\frac{\alpha_1}{a_1}+\cdots+
    \frac{\alpha_k}{a_k}\right).
\]
This suggests assigning each variable \(y_j\) a  weight
of \(1/a_j\) and defining the \emph{weighted degree} of a
monomial \(y_1^{\alpha_1}\cdots y_k^{\alpha_k}\) to be
\(\sum_{j=1}^k\alpha_j/a_j\). In particular, each of the
\(k\) leading powers \(y_j^{a_j}\) has weighted degree one.

The key ingredient in our analysis is an exponential sum
estimate of Adolphson and Sperber~\cite{AS87,AS89} (\cref{thm:as}), which
allows us to work directly with weighted degree, avoiding
the above change of variables altogether. As we show in
\cref{lem:weighted}, to obtain a bias bound of
\(\prod_{j=1}^k(a_j-1)/\sqrt{q}^{\,k}\), it suffices to
establish the following claim.

\begin{claim}[Informal version of \cref{lem:restriction}]\label{cl:overview-restriction}
The polynomial \(P\) takes the form
\[
    P(y)=\lambda_s\big(y_1^{a_1}+\cdots+y_k^{a_k}\big)+R(y),
\]
where every monomial of \(R\) has weighted degree strictly
less than one.
\end{claim}

It is here that we exploit the second property established in
\cref{cl:overview-degrees}, namely, that the degrees \(D_i\)
are strictly decreasing with \(i\). Consider any \(i\notin I\).
Whenever \(y_j\) occurs in \(L_i\), we have \(i_j<i\) by
\cref{cl:overview-pivots}, and hence \(a_j=D_{i_j}>D_i\).
Thus, every variable occurring in \(L_i\) has weight strictly
less than \(1/D_i\). Since \(P_i(L_i(y))\) has total degree at
most \(D_i\), every monomial in it has weighted degree strictly
less than one, proving the claim.\footnote{Dvir and
Lovett~\cite{DL12} used a similar choice of coordinates and
degree comparison in their construction of subspace-evasive sets.}

We briefly explain how the estimate of Adolphson and Sperber applies
to polynomials of this form. Define the exponent vector of a monomial
\(y_1^{u_1}\cdots y_k^{u_k}\) to be \(u=(u_1,\ldots,u_k)\). Consider the  Newton polytope
at infinity of \(P\) (\cref{def:newton}), defined as the convex
hull of the origin and the exponent vectors of the monomials
of \(P\). By \cref{cl:overview-restriction}, every exponent
vector \(u\) of \(P\) satisfies \(\sum_{j=1}^k u_j/a_j\le 1\),
with equality precisely for the \(k\) vectors
\(a_1e_1,\ldots,a_ke_k\), where the \(e_j\)'s are the standard
basis vectors. Thus, the Newton polytope at infinity of \(P\)
is the simplex with vertices \(0,a_1e_1,\ldots,a_ke_k\).

The estimate in~\cref{thm:as} requires a nondegeneracy
condition on each face of the simplex that does not contain
the origin. Fix such a face \(\tau\) and let \(P_\tau\) denote
the sum of the terms of \(P\) whose exponent vectors lie on
\(\tau\). We need to show that the partial derivatives of
\(P_\tau\) have no common zero in
\((\overline{\Fq}\setminus\{0\})^k\), where \(\overline{\Fq}\)
denotes the algebraic closure of \(\Fq\).

Since \(\tau\) lies on the hyperplane \(\sum_{j=1}^k u_j/a_j=1\),
no monomial of \(R\) contributes to \(P_\tau\). Thus,
\(P_\tau(y)=\lambda_s\sum_{j\in J}y_j^{a_j}\) for some nonempty
\(J\subseteq[k]\). Fix any \(j\in J\). Recall that \(q\) is prime, so
\(1\le a_j<q\) implies that \(a_j\ne0\) in \(\Fq\).
Since \(\lambda_s\ne0\), the partial derivative
\(\partial P_\tau/\partial y_j=\lambda_s a_j y_j^{a_j-1}\)
is nonzero at every point in
\((\overline{\Fq}\setminus\{0\})^k\). Thus, the partial
derivatives of \(P_\tau\) have no common zero in this set,
establishing the required nondegeneracy condition.

Applying \cref{thm:as} now gives exactly the same product bound
as in the special case where all nonfree coordinates are constant. We have,
\[
   \abs{\E_{x\in V}[\eqchar{P_\lambda(x)}]}
   = \abs{\E_{y\in\Fq^k}[\eqchar{P(y)}]}
   \le \prod_{j=1}^k\frac{a_j-1}{\sqrt q}
   \le (2n/\sqrt q)^k.
\]
This proves~\eqref{eq:overview-bias}.

Finally, to extend our construction to arbitrary finite fields,
we simply skip multiples of the characteristic in our list of
exponents. This ensures that the partial derivatives above
remain nonzero, while preserving the ordering of the degrees
and keeping the largest exponent below \(4n\).

\section{Preliminaries}\label{sec:prelim}

We write \(\X\sim\Omega\) for a random variable over a finite set \(\Omega\).
We abbreviate \(\U_{\Fq^m}\) to \(\U_m\).

Let \(\Fq\) be a finite field of characteristic \(p\).
An affine source of dimension \(k\) can be written as
\(\X=A\U_k+b\), where \(A\in\Fq^{n\times k}\) has rank \(k\)
and \(b\in\Fq^n\).  An affine source of larger dimension is a convex combination of such sources.

\subsection{XOR lemma}\label{sec:xor}

An additive character of \(\Fq^m\) is a map \(\chi\) from \(\Fq^m\)
to the complex unit circle satisfying \(\chi(u+v)=\chi(u)\chi(v)\)
for all \(u,v\in\Fq^m\).
Write \(q=p^h\) and let \(\operatorname{Tr}:\Fq\to\Fp\) denote
the absolute trace, given by
\(\operatorname{Tr}(z)=\sum_{i=0}^{h-1}z^{p^i}\).
We use the nontrivial additive character
\(\eqchar{z}=\exp(2\pi\mathrm{i}\operatorname{Tr}(z)/p)\).
The bias of \(\Y\sim\Fq\) is \(\abs{\E[\eqchar{\Y}]}\).
For \(u,v\in\Fq^m\), denote their inner product by
\(\ip{u}{v}=\sum_{i=1}^m u_i v_i\).
The nontrivial additive characters of \(\Fq^m\) are precisely the
maps \(z\mapsto\eqchar{\ip{\lambda}{z}}\) for nonzero \(\lambda\in\Fq^m\).

\begin{lemma}[Vazirani's XOR lemma, see e.g.\ {\cite{Rao07}}]\label{lem:xor}
Let \(\ZZ\sim\Fq^m\). If \(\ip{\lambda}{\ZZ}\) has bias at most \(\beta\)
for every nonzero \(\lambda\in\Fq^m\), then
\(\TV(\ZZ,\U_m)\le\tfrac12 q^{m/2}\beta\).
\end{lemma}

\subsection{An exponential sum estimate}\label{sec:sums}

We state the exponential sum estimate of Adolphson and Sperber
and show how to check its hypotheses using weighted degree. For a monomial
\(y_1^{u_1}\cdots y_k^{u_k}\), define its exponent vector as \(u=(u_1,\ldots,u_k)\).

\begin{definition}[Newton polytope at infinity]\label{def:newton}
Let \(F(y)=\sum_\alpha b_\alpha y^\alpha\in\Fq[y_1,\ldots,y_k]\),
where \(y^\alpha=\prod_{j=1}^k y_j^{\alpha_j}\).
The  Newton polytope at infinity of \(F\), denoted by \(\NP(F)\),
is the convex hull in \(\mathbb R^k\) of the origin and the exponent
vectors \(\alpha\) with \(b_\alpha\ne0\).
\end{definition}

We will only need the case where \(\NP(F)\) is a simplex.
Each face \(\tau\) of a simplex is the convex hull of a nonempty
subset of its vertices. Let \(F_\tau\) be the sum of the terms
of \(F\) whose exponent vectors lie on \(\tau\).
We say that \(F\) is \emph{nondegenerate} if, for every face \(\tau\)
that does not contain the origin, the partial derivatives of \(F_\tau\)
have no common zero with all coordinates nonzero, even over the
algebraic closure of \(\Fq\).

\begin{theorem}[Adolphson--Sperber {\cite[Theorem~3 and equations~(12)--(13), p.~285]{AS87}}]\label{thm:as}
Let \(F\in\Fq[y_1,\ldots,y_k]\) be nondegenerate. Suppose that
\(\NP(F)\) is the simplex with vertices \(0,a_1e_1,\ldots,a_ke_k\),
where the \(a_j\)'s are positive integers and the \(e_j\)'s are
the standard basis vectors of \(\mathbb R^k\). Then
\[
    \abs{\E_{y\in\Fq^k}[\eqchar{F(y)}]}
       \le q^{-k/2}\prod_{j=1}^k(a_j-1).
\]
\end{theorem}

\Cref{thm:as} also follows from a more general result of Denef and
Loeser~\cite[Theorem~9.2]{DL}.

The next lemma gives the form of \cref{thm:as} that we use
in \cref{sec:analysis}.
Given positive integers \(a_1,\ldots,a_k\), assign \(y_j\) weight
\(1/a_j\). The  weighted degree of \(y^\alpha\) is then
\(\sum_j\alpha_j/a_j\). In particular, each \(y_j^{a_j}\) has
weighted degree one.

\begin{lemma}\label{lem:weighted}
Let \(a_1,\ldots,a_k\) be positive integers not divisible by \(p\),
and let \(c_1,\ldots,c_k\in\Fq^\times\). If
\(P(y)=\sum_j c_jy_j^{a_j}+R(y)\) and every monomial of \(R\) has
weighted degree less than one, then
\[
       \abs{\E_{y\in\Fq^k}[\eqchar{P(y)}]}
           \le q^{-k/2}\prod_{j=1}^k(a_j-1).
\]
\end{lemma}

\begin{proof}
The simplex with vertices \(0,a_1e_1,\ldots,a_ke_k\) consists of
all \(u\in\mathbb R_{\ge0}^k\) with \(\sum_j u_j/a_j\le1\).
Every exponent vector of \(P\) lies in this simplex, and each
nonzero vertex occurs since \(c_j\ne0\). Thus the simplex is
exactly \(\NP(P)\).

Every face \(\tau\) of this simplex that avoids the origin is
the convex hull of a nonempty subset of the vertices \(a_je_j\). In
particular, it lies on the hyperplane \(\sum_j u_j/a_j=1\).
No term of \(R\) lies on this hyperplane, so
\(P_\tau=\sum_{j\in J}c_jy_j^{a_j}\) for some nonempty
\(J\subseteq[k]\). For any \(j\in J\), the partial derivative
\(a_jc_jy_j^{a_j-1}\) is nonzero whenever \(y_j\ne0\), since
\(p\nmid a_j\). Thus \(P\) is nondegenerate, and the bound
follows from \cref{thm:as}.
\end{proof}

For \(k=1\), \cref{lem:weighted} recovers the classical Weil bound
\((a_1-1)/\sqrt q\).

\section{Affine extractors with exponentially small error}\label{sec:main}

In this section, we prove the following result.

\begin{theorem}[Main theorem]\label{thm:main}
Let \(0<\delta,\eps<1\) and let \(\Fq\) be a finite field of size
\(q\ge(4n)^{4/\delta}\). For every \(k\ge(4/\delta)\log_q(1/\eps)\),
there is an explicit \((k,\eps)\)-affine extractor
\(\Ext:\Fq^n\to\Fq^m\) with output length \(m=(1-\delta)k\).
In fact, the error is at most \(\tfrac12 q^{-\delta k/4}\).
\end{theorem}

 If we insist on outputting bits, we can simply identify
\(\Fq^m\) with \(\{0,\ldots,q^m-1\}\) and reduce the output
modulo \(2^b\). For any \(b\le m\log q-\log(1/\eps)\), this
increases the error by at most \(2^b/(2q^m)\le\eps/2\).
Since the error in \cref{thm:main} is at most
\(\frac12 q^{-\delta k/4}\le\eps/2\), we obtain \(b\) bits
with error at most \(\eps\).

In \cref{sec:construction}, we present the construction.
In \cref{sec:analysis}, we show that every nonzero linear combination
of the outputs, when restricted to a \(k\)-dimensional affine subspace,
has the form required by \cref{lem:weighted}.

\subsection{Construction}\label{sec:construction}

Let \(d_1<d_2<\cdots<d_{n+m-1}\) be the \(n+m-1\) smallest
positive integers not divisible by \(p\).
For \(x=(x_1,\ldots,x_n)\in\Fq^n\), define
\begin{equation}\label{eq:ext}
             \Ext(x)_j=\sum_{i=1}^n x_i^{d_{n-i+j}},
             \qquad j\in[m].
\end{equation}
When \(q\) is prime, \(d_{n-i+j}=n-i+j\)
since \(n-i+j<q\). The first output uses the exponents
\(d_n,d_{n-1},\ldots,d_1\).
For each successive output, we move every exponent one position
forward in the list. In characteristic two, up to reversing the
order of the input coordinates and shifting the output index by one,
these are precisely the polynomials to which Gabizon and
Raz~\cite[Lemmas~4.1 and~5.2]{GR} applied the trace map to extract bits
from affine lines.

Since consecutive exponents differ by at most two, \(d_s\le 2s-1\).
Thus the largest exponent \(d_{n+m-1}\) is less than \(4n\) for
the output lengths we consider. For each \(i\), we compute
\(x_i^{d_{n-i+1}}\) by repeated squaring in \(O(\log n)\) field
operations. Each successive power requires at most two more
multiplications by \(x_i\), so we can evaluate \(\Ext\) using
\(O(n(m+\log n))\) field operations.

\subsection{Analysis}\label{sec:analysis}

Fix an affine source \(\X\) of dimension \(k\). We will show that
for every nonzero \(\lambda\in\Fq^m\), the linear combination
\(\ip{\lambda}{\Ext(\X)}=\sum_{j=1}^m\lambda_j\Ext(\X)_j\)
has bias at most \((4n/\sqrt q)^k\). By \cref{lem:xor}, this gives
error at most \(\tfrac12 q^{(m-k)/2}(4n)^k\).

Fix a nonzero \(\lambda\in\Fq^m\) and let
\(P_\lambda(x)=\ip{\lambda}{\Ext(x)}\). By~\eqref{eq:ext},
we have \(P_\lambda(x)=\sum_{i=1}^n P_i(x_i)\), where
\(P_i(Z)=\sum_{j=1}^m\lambda_j Z^{d_{n-i+j}}\).
Let \(D_i=\deg(P_i)\) and let \(s\) be the largest index
with \(\lambda_s\ne0\).

\begin{claim}\label{cl:degrees}
For every \(i\in[n]\), the leading term of \(P_i(Z)\) is
\(\lambda_s Z^{d_{n-i+s}}\). In particular, the degrees
\(D_i=d_{n-i+s}\) satisfy \(D_1>\cdots>D_n\) and
\(p\nmid D_i\) for every \(i\in[n]\).
\end{claim}
\begin{proof}
Since \(d_{n-i+j}\) is strictly increasing with \(j\), the term
indexed by \(s\) is the leading term of \(P_i\). The remaining
assertions follow from the definition of the sequence of exponents.
\end{proof}

To exploit this ordering, we choose \(k\) independent uniform
coordinates of the source so that every other coordinate depends
only on those chosen earlier. We call the coordinates indexed by
\(i_1,\ldots,i_k\) in \cref{cl:pivots} the free coordinates.
We use the following observation of Bourgain, Dvir
and Leeman~\cite{BDL}.

\begin{claim}\label{cl:pivots}
There are indices \(i_1<\cdots<i_k\) and an affine map
\(L=(L_1,\ldots,L_n):\Fq^k\to\Fq^n\) such that \(\X\) has the same
distribution as \(L(\U_k)\) and \(L_{i_j}(y)=y_j\) for every \(j\).
For every other \(i\), \(L_i\) depends only on variables \(y_j\)
with \(i_j<i\).
\end{claim}

The next lemma is the main step in the analysis. We use
the ordering of the degrees established in \cref{cl:degrees}
and the choice of free coordinates in \cref{cl:pivots} to
show that the restriction of \(P_\lambda\) to the affine
subspace has the form required by \cref{lem:weighted}.

\begin{lemma}\label{lem:restriction}
With the notation of \cref{cl:degrees,cl:pivots}, let \(a_j=D_{i_j}\)
and give \(y_j\) weight \(1/a_j\). Then
\[
      P_\lambda(L(y))=\sum_{i=1}^n P_i(L_i(y))
      =\lambda_s\sum_{j=1}^k y_j^{a_j}+R(y),
\]
where every monomial of \(R\) has weighted degree strictly less than one.
\end{lemma}
\begin{proof}
For \(i=i_j\), the polynomial \(P_i(L_i(y))=P_{i_j}(y_j)\) has
leading term \(\lambda_s y_j^{a_j}\) of weighted degree one. All its
remaining terms have weighted degree strictly less than one.

For any other \(i\), each \(y_j\) occurring in \(L_i\) satisfies
\(i_j<i\) by \cref{cl:pivots}, so \(a_j=D_{i_j}>D_i\) by
\cref{cl:degrees}. Every monomial of \(P_i(L_i(y))\) has ordinary
degree at most \(D_i\) and uses only variables of weight strictly
less than \(1/D_i\). Its weighted degree is therefore strictly
less than one.
\end{proof}

We can now apply the exponential sum estimate to bound the bias.

\begin{lemma}\label{lem:bias}
For every nonzero \(\lambda\in\Fq^m\), the bias of
\(P_\lambda(\X)\) is at most
\(\big((d_{n+m-1}-1)/\sqrt q\big)^k\).
\end{lemma}
\begin{proof}
By \cref{cl:degrees,cl:pivots,lem:restriction},
\(P_\lambda(\X)\) has the same distribution as
\(\lambda_s\sum_{j=1}^k y_j^{a_j}+R(y)\) for uniform \(y\in\Fq^k\).
Since \(\lambda_s\ne0\), \(p\nmid a_j\) and \(a_j\le d_{n+m-1}\)
for every \(j\), \cref{lem:weighted} gives
\[
   \abs{\E[\eqchar{P_\lambda(\X)}]}
      \le q^{-k/2}\prod_{j=1}^k(a_j-1)
      \le q^{-k/2}(d_{n+m-1}-1)^k .\qedhere
\]
\end{proof}

\begin{proof}[Proof of \cref{thm:main}]
Combining \cref{lem:xor,lem:bias}, we obtain
\begin{equation}\label{eq:tradeoff}
    \TV(\Ext(\X),\U_m)
    \le \tfrac12 q^{(m-k)/2}(d_{n+m-1}-1)^k
    \le \tfrac12 q^{(m-k)/2}(4n)^k .
\end{equation}
Taking \(m=(1-\delta)k\) and using \(4n\le q^{\delta/4}\), we get
\(\TV(\Ext(\X),\U_m)\le\tfrac12 q^{-\delta k/4}\le\eps\),
where the last inequality follows from \(k\ge(4/\delta)\log_q(1/\eps)\).
\end{proof}

\bibliographystyle{alpha}
\begingroup
\small
\bibliography{affine-extractors}
\endgroup
\end{document}